\documentclass[twocolumn,trackchanges]{aastex631}

\newcommand\msun{M_\odot}

\usepackage{color}

\shorttitle{The origin of NGC~1841}
\begin{document}

\title{The origin of NGC~1841: accretion versus in-situ tidal 
scattering in the Large Magellanic Cloud}

\author[0000-0002-8679-0589]{Andr\'es E. Piatti}
\affiliation{Instituto Interdiskiplinario de Ciencias B\'asicas (ICB), CONICET-UNCuyo, Padre J. Contreras 1300, M5502JMA, Mendoza, Argentina}
\affiliation{Consejo Nacional de Investigaciones Cient\'{\i}ficas y T\'ecnicas (CONICET), Godoy Cruz 2290, C1425FQB,  Buenos Aires, Argentina}
\email{e-mail: andres.piatti@fcen.uncu.edu.ar}

\begin{abstract}
The origin of the ancient globular cluster NGC~1841 in the Large Magellanic Cloud 
(LMC) remains a subject of intense debate, centered on whether its extreme kinematics
and low metallicity mandate an accreted origin or reflect the high-energy tail of a 
native population. We investigate this problem through a four-pronged analytical 
framework integrating multivariate phase-space analysis, geometric sensitivity mapping, 
stochastic chemical enrichment modeling, and systematic progenitor filter testing.
Our 6D Cartesian phase-space analysis of coeval ancient clusters confirms
that NGC~1841 is a highly significant outlier, sitting near the mathematical
boundary of the 15 cluster sample. Geometric sensitivity mapping further
confirms that the cluster's polar orbit is robust, with 0.00$\%$ of Monte Carlo
realizations reaching the unbound runaway threshold ($i \le$ 38$^\circ$).
Furthermore, first-order stochastic enrichment calculations using core-collapse
supernova yields show that the cluster's metallicity deficiency can be reproduced
by a localized under-enriched pocket in an inhomogeneous primordial interstellar
medium, although turbulent mixing timescales are not modeled here. Finally,
progenitor testing across surviving dwarf satellites rules out known hosts via
kinematic and mass-budget constraints, while remaining consistent with accretion
from an early, completely disrupted progenitor. We conclude that while the polar
orbit excludes standard unbound runaway ejection, current observational evidence
remains agnostic between bound in-situ tidal scattering and an early, disrupted
accretion event.
\end{abstract}


\section{Introduction}

According to the standard $\Lambda$ cold dark matter ($\Lambda$CDM) cosmological 
paradigm, the growth and evolution of massive galaxies are driven by a hierarchical 
assembly process characterized by the continuous merging and accretion of smaller 
structures \citep{wr1978,oseretal2010}. Within this framework, globular clusters 
(GCs) serve as vital fossil records, preserving the kinematic and chemical imprints 
of their host galaxy's assembly history \citep{sz1978,massarietal2019}. While the 
Milky Way (MW) exhibits a clear bimodality between its in-situ disk population and
its ex-situ halo clusters, the Large Magellanic Cloud (LMC), the MW's most massive 
satellite, presents a more complex and contentious case \citep{bennetetal2022,vasiliev2023}.

For decades, line-of-sight velocity measurements suggested that the ancient LMC 
GCs formed a single, flattened rotating disk population with little evidence for
a captured halo \citep{getal06,shetal10}. However, the advent of high-precision 
astrometry from the {\it Gaia} mission and the Hubble Space Telescope ($HST$) has 
challenged this view, revealing clusters with peculiar dynamics that defy simple 
disk rotation \citep{piattietal2019}.

The science case for the ex-situ origin of NGC~1841 rests on two primary pillars
 established by the Cluster Ages to Reconstruct the Milky Way Assembly (CARMA) project: 
its unique position in the age-metallicity relation (AMR) and its extreme polar orbit
\citep{niederhoferetal2025}. NGC~1841 appears to be 
approximately 1 Gyr younger than other metal-poor LMC building blocks like Hodge~11 
and NGC~2005, yet it remains significantly more metal-poor than its coeval peers, 
which suggests a formation environment with a slower chemical enrichment rate than 
the early LMC. Kinematically, the cluster resides on a highly eccentric 
($e \approx$ 0.90 $\pm$ 0.04) and nearly 
perpendicular orbit ($i \approx$ 69$^\circ \pm$ 6$^\circ$) reaching heights of $\sim$ 15 
kpc above the LMC disk plane. This combination of chrono-chemical and dynamical
properties led \citet{niederhoferetal2025} to conclude that NGC~1841 was likely accreted 
from a smaller dwarf galaxy or stripped from the Small Magellanic Cloud (SMC).

Alternatively, extreme kinematics may arise from internal tidal scattering within
the LMC-SMC-MW triplet \citep{piattietal2018c}. Numerical simulations of escaping
clusters show that runaway objects from massive hosts like the LMC can populate
extreme regimes in the $(R_{ap}, e)$ plane (the butterfly distribution), reaching
eccentricities up to 0.90 and apogalactic distances of 400 kpc
\citep{rostamishirazietal2022,rostamishirazietal2024}, with inclination increases
of up to $\sim$20$\degr$ relative to the LMC disk. However, those runaway models
apply to gravitationally unbound escapers, whereas NGC~1841 remains bound to the
LMC on a nearly perpendicular orbit. Consequently, while standard unbound runaway
ejection is excluded, distinguishing between bound in-situ tidal scattering and
an accretion event remains an open dynamical question.

Dynamical agitation within the LMC system is already established for other native clusters;
for example, NGC~2210 exhibits a significantly inclined orbit ($i \approx$ 37$\degr$) 
relative to the stellar disk, yet it is classified as a native member because its age and
metallicity align with the LMC’s age-metallicity relation 
\citep{bennetetal2022,niederhoferetal2025}.
The transformation of sky positions and bulk motions into the LMC-centric 
frame requires robust formalisms \citep{vdmc2001, vdmareletal2002} to avoid
 a coordinate boundary artifact.

From the chemical points of view, \citet{ph2023}
demonstrated that chemical outliers like NGC~2005 do not mandate 
ex-situ formation, as localized inhomogeneities in the early LMC interstellar medium 
(ISM) can produce such signatures. 
Furthermore, 
the absence of $r$-process enrichment in LMC stars with [Fe/H] $<$ -2.8 is consistent 
with a minimum delay timescale of $\sim$ 100 Myr for neutron star binary mergers, 
indicating that the galaxy's earliest building blocks formed in a distinct environment 
\citep{ohetal2023}.
This stochastic framework suggests that NGC~1841 may represent the under-enriched tail 
of the early LMC gas reservoir rather than a captured system.
Even when pursuing an ex-situ origin, the identification of a viable progenitor remains 
a significant challenge due to a mass-budget paradox: while several known dwarf satellites 
satisfy kinematic kinship filters 
($P \ge 0.67$, $P=N_{true}$/729 represents the error-grid association fraction
defined mathematically in Section 2.4) \citep{mcconnachie2012,drlicawagneretal2020,paceetal2022},
the majority are physically disqualified as potential hosts.

 Specifically, Draco~I, Ursa Minor~I, and Tucana~II possess total stellar masses
($M_* \sim$ 10$^{3.5}$-10$^{5.4}$ $\msun$) comparable to or lower than the
cluster itself ($\sim$ 3 $\times$ 10$^5$ $\msun$), falling far below the progenitor
stellar mass floor ($M_* \sim$ 10$^7$ $\msun$) and natal gas cloud mass
($\sim$ 5 $\times$ 10$^7$ $\msun$) required for massive GC production
\citep{eadieetal2022,ph2023}. Meanwhile, although Sagittarius~I meets the mass
threshold \citep[$M_* \sim$ 2 $\times$ 10$^7$ $\msun$;][]{lm2010}, NGC~1841's
mono-metallic iron profile is consistent with both non-nuclear accreted clusters
and native LMC clusters (Section 2.4). Building upon the foundational kinematic
and chrono-chemical results of \citet{niederhoferetal2025} and
\citet{bennetetal2022}, this paper establishes a complementary multi-disciplinary
quantitative framework for NGC~1841, demonstrating that current observational
constraints remain consistent with both bound in-situ tidal scattering and an
early, disrupted accretion event.

\section{Analysis and discussion}

The investigation into the origin of NGC~1841 utilizes a four-pronged
analytical framework designed to complement recent chrono-dynamic studies
\citep{niederhoferetal2025} by testing the null hypothesis of in-situ tidal
scattering and localized chemical inhomogeneity alongside ex-situ accretion.
Our analysis proceeds through: (i) multivariate outlier detection using the 
squared Mahalanobis distance ($D_M^2$) to assess phase-space significance 
within a coeval population; (ii) geometric sensitivity mapping to determine 
the model-dependency of the polar classification; (iii) a quantitative 
stochastic enrichment calculation to evaluate the 
feasibility of in-situ formation; and (iv) systematic progenitor filter 
testing across 41 known dwarf satellites to identify viable external sources.

\subsection{Multivariate outlier detection in 6D phase-space}

The Mahalanobis distance ($D_M$) is a multi-dimensional generalization of the number 
of standard deviations a point is from the mean of a distribution. Unlike the 
Euclidean distance, which treats all axes as independent and isotropic, $D_M$ 
accounts for the covariance between variables, effectively deforming the 
coordinate space into a unit-regularized distribution where the correlation 
between positions and velocities is normalized 
\citep{vdmareletal2002, walkeretal2006, bennetetal2022}.
 To ensure mathematical rigor, we perform this analysis in a 3D Cartesian LMC-centric
frame ($X$,$Y$,$Z$,$V_X$,$V_Y$,$V_Z$). We emphasize that because the LMC's bulk
trajectory around the Milky Way is explicitly subtracted, all derived phase-space 
quantities, including squared Mahalanobis distances ($D_M^2$) and orbital inclinations
($i \approx$ 69$\degr$$\pm$6$\degr$), measure peculiar internal dynamics strictly 
within the LMC rest frame, rather than Galactocentric orbital motion.

For a cluster represented by a 6D Cartesian phase-space vector $\mathbf{x} = 
(X,Y,Z,V_X,V_Y,V_Z)$, the squared Mahalanobis distance to the population mean 
vector $\mu$ is defined as:\\

$D_M^2 = (\mathbf{x} - \mu)^T \mathbf{\Sigma}^{-1} (\mathbf{x} - \mu)$\\

\noindent where $\mathbf{\Sigma}^{-1}$ is the inverse of the 6 $\times$ 6 covariance 
matrix of the population. The covariance matrix $\mathbf{\Sigma}$ encapsulates 
the internal velocity dispersion and the spatial arrangement of the system, 
defined as:\\

$\mathbf{\Sigma}_{ij} = E[(x_i - \mu_i)(x_j - \mu_j)]$\\

\noindent where $\mu$ and  $\mathbf{\Sigma}$ represent the sample mean and sample 
covariance matrix estimated internally from the 15 coeval clusters.

\noindent Under the single Gaussian null hypothesis, which posits that the LMC cluster 
system (both disk and halo-like) formed concurrently during a single, fast
collapse, the distribution of $D_M^2$ values for the population has 
conventionally been assumed to follow $\chi^2$ distribution with $k$=6 degrees of freedom \citep{piattietal2019, bennetetal2022}.
However, this asymptotic $\chi^2$ approximation is statistically 
invalid when the mean and covariance matrix are internally estimated from the same small
 dataset of $N$=15 clusters. In this finite-sample regime, the internally estimated squared 
Mahalanobis distances follow a scaled Beta distribution: \\

$\frac{N}{(N-1)^2} D_M^2\sim{\rm Beta}(a=\frac{p}{2},b=\frac{N-p-1}{2})={\rm Beta}(3,4)$\\

\noindent where $p$ = 6 is the dimensionality and $N$ = 15 is the sample size. This scaling 
imposes a strict, hard mathematical upper bound on the maximum possible distance a cluster 
can have from the sample mean, defined by $D_{max}^2 = \frac{(N-1)^2}{N} = 
\frac{14^2}{15} \approx$ 13.067. Alternatively, to eliminate the self-estimation bias of the covariance 
matrix, we can treat NGC~1841 as an independent candidate object and evaluate its 
significance using a Leave-One-Out (LOO) predictive F-test. 
In this LOO framework, the 
mean and covariance are estimated from the remaining $N_{\rm train} = N - 1 = 14$ clusters, and the predictive 
distance $D_{LOO}^2$ maps to an F-distribution:\\

$\frac{N_{\rm train} (N_{\rm train} - p)}{p (N_{\rm train} - 1) (N_{\rm train} + 1)} D_{LOO}^2 \sim {\rm F}_{p,N_{\rm train}-p} = {\rm F}_{6,8}$\\

\noindent These rigorous formulations allow us to map the distance of any cluster directly 
to a $p$-value, which represents the tail probability of obtaining a distance at least as 
extreme as the observed value under the null hypothesis.
A cluster is only considered a statistically significant outlier if its 
$p$-value falls below the $\alpha$ = 0.05 threshold.
While \citet{niederhoferetal2025} classified NGC~1841 as an outlier based on a
combination of orbital parameters (such as eccentricity and inclination) and
velocity components, here we complement their analysis by evaluating its global
phase-space significance using the 6D $D_M^2$.
Rather than evaluating individual or derived orbital summary statistics separately,
$D_M^2$ provides a covariance-aware metric that accounts for non-zero correlations
across the full 6D Cartesian state vector $(X, Y, Z, V_X, V_Y, V_Z)$ simultaneously.
A critical refinement in our methodology is the removal of young cluster bias. As noted by 
\citet{piattietal2019} and \citet{bennetetal2022}, 
young clusters (log(age /yr) $<$ 9.5) are
kinematically colder and form a tighter correlation with the stellar disk, having had
significantly less time to be tidally agitated by the LMC's internal dynamics and 
interactions with the SMC and MW. 
Including these objects artificially narrows the covariance matrix of the whole group,
making ancient GCs appear more anomalous than they truly are. By restricting the sample 
to the 15 ancient globular clusters (age $>10$ Gyr) we provide a physically consistent 
coeval comparison. Nonetheless, we must add the crucial physical caveat that with only 
$N$ = 15 clusters and $p$ = 6 phase-space dimensions, the estimation of a full 6$\times$6 
covariance matrix is subject to significant small-sample uncertainty, which we propagate 
through our significance thresholds.

The specific 6D Cartesian phase-space variables used in this analysis 
are presented in Table~\ref{tab1}. These values were derived using the 
fixed LMC geometric parameters from the \citet{niederhoferetal2025} framework: dynamical 
center $(\alpha_0,
\delta_0) = (79.95^\circ, -69.31^\circ)$, distance $D_{LMC}$ = 49.90 kpc, inclination 
$i = 33.5^\circ$, and line-of-nodes $\Theta = 129.8^\circ$. The 6D phase-space
variables were calculated from Right Ascension and Declinations ($\alpha$, $\delta$), heliocentric
distances ($d$), proper motions ($\mu _{\alpha}$ cos($\delta$),$\mu _{\delta}$), and
line-of-sight velocities ($V_{los}$) taken from \citet{bennetetal2022} and 
\citet{niederhoferetal2025}, respectively. The 3D space velocity of the LMC center
of mass was adopted from the dynamical models of \citet{kacharovetal2024}. 
These models provide the necessary physical baseline to distinguish the internal 
peculiar motion of individual clusters from the galaxy's overall trajectory 
through the MW halo.

\begin{figure*}
\includegraphics[width=\columnwidth]{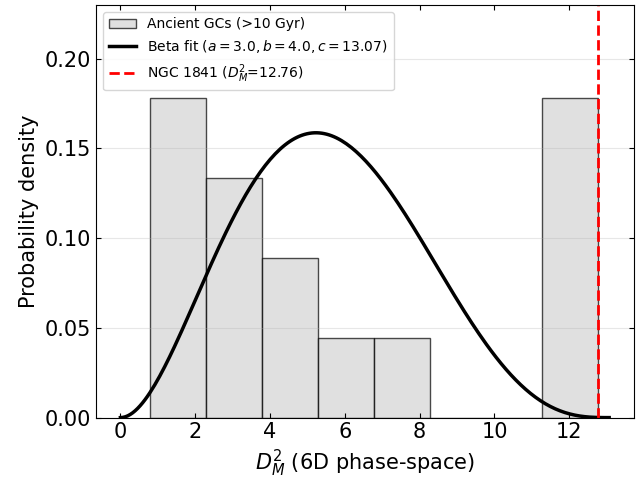}
\includegraphics[width=\columnwidth]{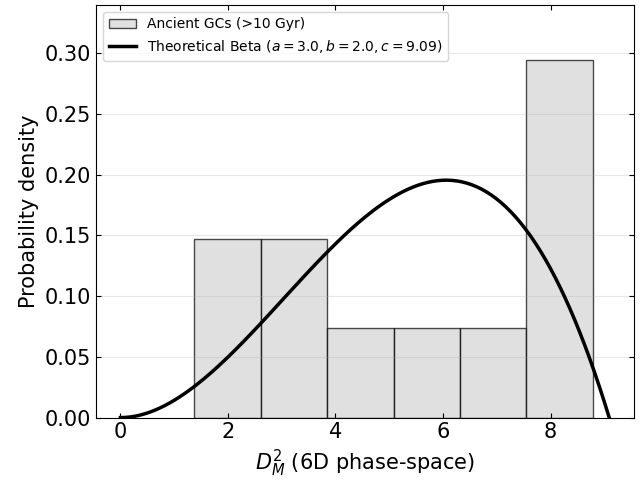}
\caption{Probability density distribution of the squared Mahalanobis distance $D_M^2$ for 
the ancient LMC globular clusters (age $>$ 10 Gyr). {\it Left panel:}
Full coeval sample ($N$=15, $p$=6; light grey histogram) compared against the exact 
finite-sample theoretical Beta probability density function scaled to the Mahalanobis domain 
($a$=3, $b$=4, $c$=13.07; black solid curve), which drops to zero at the maximum sample 
boundary $D_{max}^2 \approx$ 13.07. The red dashed vertical line marks NGC~1841 at 
$D_M^2$ = 12.76 (97.6$\%$ of the sample boundary). {\it Right panel:}
Core sample ($N$=11, $p$=6) after removing the four high-energy outliers (NGC~1841, 
NGC~1466, Reticulum, and NGC~2257) to eliminate covariance inflation, compared 
against the corresponding theoretical Beta(a=3.0, b=2.0, c=9.09) distribution bounded 
at $D_{max}^2$ = 9.09. Evaluated out-of-sample against the $N$=11 baseline, the four 
excluded clusters lie far off-scale at $D_{M,out}^2$ = 236.27-1112.09 ($p \le$ 3.0 
$\times$ 10$^{-3}$), where the theoretical Beta probability density is identically zero.}
\label{fig1}
\end{figure*}

The results of this refined analysis are presented in Table~\ref{tab2}.
Under the corrected Cartesian phase-space 
and finite-sample Beta distribution treatment, NGC~1841 would seem to be an 
undeniable, highly significant phase-space outlier, sitting at $D_{M}^2$ = 12.76 
with an exact tail probability of $p$ = 0.000005 (5$\times$10$^{-6}$). Similarly, 
the  LOO predictive F-test yields an 
outlier significance of $p$ =  0.000005 (5$\times$10$^{-6}$).
While this result proves that NGC~1841 resides in an extreme region of the 6D 
phase-space, being a statistical outlier does not automatically mandate an ex-situ 
accreted origin. Indeed, Table~\ref{tab2} and Figure~\ref{fig1} reveal that NGC~1841 
is part of a high-energy quartet of ancient clusters, including NGC~1466 
($D_{M}^2$ = 12.50, $p$ = 0.00005), 
Reticulum ($D_{M}^2$ = 11.78, $p$ = 0.0012), and NGC~2257 ($D_{M}^2$ = 11.55, $p$ = 
0.0022), that all reside 
near the sample's mathematical boundary ($D_{max}^2$ $\approx$ 13.07). 
However, because $D_M^2$ is a scalar radial distance in 6D phase space that 
discards directional vector information, this joint outlier status cannot by itself distinguish 
between collective in-situ tidal agitation, multiple independent accretion events, or a single 
ancient disrupted progenitor (such as a Gaia-Sausage-Enceladus analog) whose stripped 
clusters have since phase-mixed onto distinct orbital phases while remaining at high
 $D_M^2$. Testing a single-progenitor origin for this quartet requires comparing vector 
 integrals of motion (such as orbital angular momentum $L$ and energy $E$), 
 which is beyond the scalar $D_M^2$ metric alone.

\begin{deluxetable}{lcccccc}
\tabletypesize{\tiny}
\flushleft
\caption{Unified 6D Cartesian LMC-centric phase-space variables for the 15 ancient LMC
globular clusters used
in the multivariate outlier detection analysis.
 Data for the first 7 clusters are from \citet{niederhoferetal2025}, and the remaining ones from \citet{bennetetal2022}.}
\label{tab1}
\tablehead{\colhead{Cluster} & \colhead{$X$} & \colhead{$Y$} & \colhead{$Z$ } & \colhead{$V_X$ } & \colhead{$V_Y$} & \colhead{$V_Z$ }\\
\colhead{} & \colhead{(kpc)} & \colhead{(kpc)} & \colhead{(kpc)} & \colhead{(km/s) } & \colhead{(km/s) } & \colhead{(km/s)}}
\startdata
NGC 1841 & $-8.564$ & $9.486$ & $0.298$ & $-148.994$ & $137.159$ & $-62.700$ \\
NGC 1466 & $1.647$ & $4.089$ & $7.565$ & $-370.860$ & $234.747$ & $1.964$ \\
NGC 2257 & $-1.456$ & $-3.215$ & $-7.132$ & $35.402$ & $-302.831$ & $-142.003$ \\
Reticulum & $9.217$ & $0.440$ & $-3.688$ & $-134.938$ & $108.839$ & $29.163$ \\
Hodge 11 & $-3.304$ & $-2.176$ & $-1.288$ & $77.017$ & $-229.048$ & $-136.609$ \\
NGC 2210 & $-2.574$ & $-0.622$ & $-3.973$ & $88.955$ & $-326.132$ & $-100.938$ \\
NGC 2005 & $-0.791$ & $0.189$ & $-0.892$ & $24.916$ & $-53.322$ & $-7.614$ \\
NGC 1939 & $-0.505$ & $0.181$ & $0.200$ & $13.217$ & $17.895$ & $10.106$ \\
NGC 1898 & $-0.085$ & $-0.360$ & $1.235$ & $11.181$ & $61.209$ & $-25.523$ \\
NGC 1754 & $0.357$ & $1.507$ & $1.577$ & $-113.563$ & $132.240$ & $30.916$ \\
NGC 2019 & $-1.164$ & $-0.453$ & $0.319$ & $34.206$ & $-36.414$ & $9.701$ \\
NGC 1786 & $2.033$ & $0.881$ & $-0.478$ & $-57.258$ & $61.285$ & $43.825$ \\
NGC 1928 & $-0.168$ & $-0.397$ & $0.648$ & $4.514$ & $10.510$ & $-6.969$ \\
NGC 1916 & $-0.007$ & $-0.190$ & $0.510$ & $29.257$ & $-32.547$ & $-3.298$ \\
NGC 1835 & $0.631$ & $0.499$ & $0.950$ & $-55.352$ & $126.637$ & $-18.041$ \\
\enddata
\end{deluxetable}

\begin{deluxetable}{lccl}
\tabletypesize{\small}
\caption{Phase-space statistics for the 15 ancient LMC GCs (age $>10$ Gyr)
calculated in 3D Cartesian coordinates. The $D_M^2$ values
 and resulting $p$-values indicate the exact tail probability under the f
inite-sample Beta-distribution treatment.}
\label{tab2}
\tablehead{\colhead{Cluster} & \colhead{$D_M^2$} & \colhead{$p$-value} & \colhead{Kinematic status}}
\startdata
NGC 1841 & 12.76 & 0.000005 & Highly significant outlier \\
NGC 1466 & 12.50 & 0.000048 & Highly significant outlier \\
NGC 2257 & 11.55 & 0.002239 & Highly significant outlier \\
Reticulum & 11.78 & 0.001208 & Highly significant outlier \\
Hodge 11 & 6.04 & 0.417112 & Consistent member \\
NGC 2210 & 8.04 & 0.158924 & Consistent member \\
NGC 2005 & 1.05 & 0.991303 & Consistent member \\
NGC 1939 & 1.19 & 0.987804 & Consistent member \\
NGC 1898 & 4.08 & 0.721145 & Consistent member \\
NGC 1754 & 3.14 & 0.845905 & Consistent member \\
NGC 2019 & 2.55 & 0.906808 & Consistent member \\
NGC 1786 & 2.73 & 0.889886 & Consistent member \\
NGC 1928 & 0.79 & 0.996207 & Consistent member \\
NGC 1916 & 1.85 & 0.959561 & Consistent member \\
NGC 1835 & 3.96 & 0.738417 & Consistent member \\
\enddata
\end{deluxetable}

Figure~\ref{fig1} illustrates the result of this analysis. In Panel~(a) ($N$=15), NGC~1841 
sits at 97.6$\%$ of the absolute physical boundary ($D_{\max}^2 \approx $13.07), where the 
theoretical probability density approaches zero. However, the empirical $N$=15 histogram 
appears bimodal and deviates from the unimodal Beta(3,4) curve because the four outer-halo 
outliers (NGC~1841, NGC~1466, Reticulum, and NGC~2257) inflate the sample covariance 
matrix. To isolate the core distribution, Panel~(b) shows the recomputed Mahalanobis 
distances after excluding these four outliers ($N$=11, $p$=6), for which the finite-sample 
distribution follows Beta(a=3.0, b=2.0) bounded at $D_{max}^2$ = 10$^2$/11 = 9.09. The 
11 core clusters span $D_M^2 \in$ [1.37, 8.79] in close agreement with the theoretical 
curve. Evaluated out-of-sample against this $N$=11 core covariance baseline via the 
predictive F$_{6,5}$ test, the four excluded clusters fall completely outside the bounded 
Beta support (where the probability density is identically zero), at $D_{M,out}^2$ = 1112.09
 (F$_{6,5}$ = 84.95, $p$ = 7.2 $\times$ 10$^{-5}$) for NGC~1841, 497.06 ($p$ = 5.2 $\times$
  10$^{-4}$) for NGC~1466, 275.89 ($p$ = 2.1 $\times$ 10$^{-3}$) for NGC~2257, and 
  236.27 ($p$ = 3.0 $\times$ 10$^{-3}$) for Reticulum. Thus, while the quartet is 
  unambiguously distinct from the 11-cluster LMC core in 6D phase space, Figure~\ref{fig1} 
  supports but does not prove whether these four clusters originated from in-situ tidal 
  scattering, multiple accretions, or a single phase-mixed merger.

\subsection{Geometric sensitivity analysis of the polar orbit}

The primary evidence supporting an ex-situ origin for NGC~1841 is its classification as 
residing on a nearly perpendicular or polar orbit ($i \approx$ 69$^\circ \pm$ 6$^\circ$) 
relative to the LMC disk \citep{niederhoferetal2025}. However, orbital characterization in the Magellanic system is not a direct observation but a derived property
that is highly sensitive to the assumed geometric parameters of the LMC disk, specifically
its dynamical center $(\alpha_0, \delta_0)$, inclination ($i_{LMC}$), and line-of-nodes
($\Theta$) \citep{vdmareletal2002, bennetetal2022}. In this section, we systematically test 
the coordinate sensitivity of this orbit to determine to what extent this polar
classification is robust to disk-model assumptions.

As noted in the literature, investigations of the LMC disk geometry using different
stellar and gas tracers have yielded results that span a significant range of 
10$^\circ$--20$^\circ$, which is often triple the formal statistical uncertainties of any 
single model \citep{vdmc2001, bennetetal2022}. While \citet{niederhoferetal2025} adopted 
parameters for the LMC framework ($i_{LMC}$ = 33.5$^\circ$, $\Theta$ = 129.8$^\circ$), 
alternative valid frameworks exist. For example, \citet{vdmk14} found a lower 
inclination ($i_{LMC}$ = 26.2$^\circ \pm$ 5.9$^\circ$) and a significantly different 
line of nodes ($\Theta$ = 154.5$^\circ \pm$ 2.1$^\circ$), while the model from 
\citet{vdmc2001} used by \citet{bennetetal2022} assumes $i_{LMC}$ = 37.4$^\circ 
\pm$ 6.2$^\circ$ (see Table~\ref{tab3}). Because the line of nodes is a 
coordinate convention and not a physical origin, a shift of $\sim$ 20$^\circ$ 
 in the orientation of the LMC reference frame directly alters the projected Cartesian 
velocity components ($V_X, V_Y, V_Z$) and, consequently, the derived orbital inclination of 
the cluster.

\begin{deluxetable*}{lll}
\caption{Comparison of LMC geometric parameters and reported discrepancies used in
recent kinematic studies.}
\label{tab3}
\tablehead{\colhead{Parameter} & \colhead{\citet{bennetetal2022}} & \colhead{\citet{niederhoferetal2025} }}
\startdata
Adopted $i_{LMC}$ & $37.4^\circ \pm 6.2^\circ$ & $33.5^\circ$ \\
Adopted $\Theta$ & $-129^\circ \pm 8.3^\circ$ & $129.8^\circ$ \\
Discrepancy source & Tracer range ($10^\circ$--$20^\circ$) & Broad variety of
measurements \\
Coordinate frame & \citet{vdmc2001} & \citet{niederhoferetal2022} \\
\enddata
\end{deluxetable*}

To quantify the stability of NGC 1841's orbital parameters, we performed a Monte 
Carlo sensitivity analysis. We strictly utilized the observed 6D phase-space data 
of NGC~1841 from \citet{niederhoferetal2025} but sampled the LMC's geometry 1000 times 
within the literature-reported discrepancies, specifically drawing from uniform distributions
bounded by 26.2$^\circ \le i_{LMC} \le$ 37.4$^\circ$ and 129.8$^\circ \le \Theta \le$ 
154.5$^\circ$. For each iteration, the cluster's sky 
position and bulk motion were transformed into the LMC-centric frame using the
equations of \citet{vdmareletal2002}. The cluster's orbital inclination ($i_{cluster}$) 
relative to the LMC disk plane was derived from its angular momentum vector $\mathbf{L}$:\\

$i_{cluster} = \arccos\left(\frac{L_Z}{|\mathbf{L}|}\right)$\\

\begin{figure}
\includegraphics[width=\columnwidth]{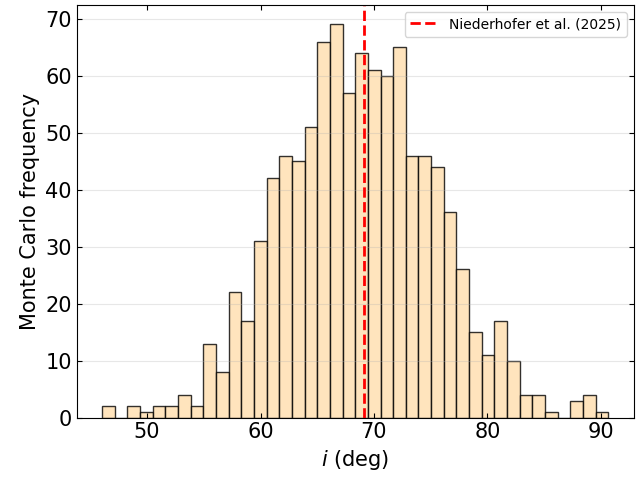}
\caption{Distribution of the NGC~1841 inclination ($i$) obtained
from Monte Carlo simulations (see Section 2.2 for details).}
\label{fig2}
\end{figure}

\noindent The simulation yielded a mean sampled inclination of 68.74$^\circ$ with a standard 
deviation of $\sigma \approx$ 6.74$^\circ$ (see Figure~\ref{fig2}). 
These results show that the polar nature of the orbit is remarkably robust against 
the range of LMC geometries reported in the literature. While the mean aligns with the 
nominal \citet{niederhoferetal2025} value, even the 2$\sigma$ lower bound allows for an inclination 
of only ($\approx$ 55$^\circ$). Shifting the assumed disk orientation within the 20$^\circ$
tracer discrepancy range does not bring the cluster's orbit into a low-inclination disk-like
configuration, but it does show that the exact inclination remains high and is consistent
 with a highly tilted disk state or a transition-regime polar orbit. This is physically
distinct from accepted native clusters like NGC 2210 ($i \approx$ 37$^\circ$)
whose native status remains under active discussion in the literature
 \citep{bennetetal2022, niederhoferetal2025}.

To test whether the derived orbit is consistent with an unbound runaway escaper,
we compare NGC~1841 against the simulated runaway inclination limit of
$i \le$ 38$^\circ$ ($\Delta i \le$ 20$^\circ$ above the LMC disk) from
\citet{rostamishirazietal2024}. Exactly 0.00$\%$ of our Monte Carlo realizations
reach $i \le$ 38$^\circ$, and only 1.50$\%$ fall below 55$^\circ$. This confirms
that NGC~1841's polar orbit is robust against LMC geometric uncertainties and
cannot be explained as a coordinate artifact or an unbound runaway product.
Crucially, however, the \citet{rostamishirazietal2024} threshold applies strictly
to gravitationally unbound escapers; because NGC~1841 remains bound to the LMC,
this comparison does not constrain bound internal 3-body tidal torquing.

Because a single 1D Cartesian velocity projection ($V_Z$) cannot capture 3D/6D
orbital orientation and sample-estimated velocity dispersions suffer from self-estimation 
bias, we refrain from using 1D velocity comparisons to contextualize orbital inclination. 
Instead, the global kinematic significance of NGC~1841 is established exclusively using 
the unbiased, covariance-aware 6D Mahalanobis distance ($D_M^2$=12.76, p=5$\times$10$^{-6}$; 
Section 2.1) evaluated under a Leave-One-Out (LOO) predictive F-test framework.

Numerical simulations show that
internal tidal scattering within the LMC-SMC-MW triplet can push
 native clusters into extreme regimes of the $(R_{ap}, e)$ plane, the butterfly 
distribution, reaching eccentricities of 0.90 and large vertical heights 
\citep{piattietal2018c, rostamishirazietal2024}.
While the polar inclination is highly robust and cannot be explained away as a coordinate
 artifact, the lack of a detailed, self-consistent dynamical simulation of in-situ
scattering in a time-dependent, multi-body potential means we must remain agnostic. A 
perpendicular orbit is a significant dynamical challenge for an in-situ model, but it
 is also insufficient to serve as definitive, unique proof of accretion. Instead,
 pending high-resolution modeling of the 3-body system, the kinematics of NGC~1841 could
plausibly be interpreted as either the extreme vertical tail of a heavily disturbed native
 population or as a captured remnant from a now-disrupted satellite, with the current
 evidence remaining agnostic between these two channels.

\subsection{Quantitative inhomogeneity calculation}

Another primary pillar of the ex-situ argument for NGC~1841 is its unique position in the 
AMR, where it appears approximately 0.4 dex more metal-poor 
than its coeval peer group within the LMC \citep{niederhoferetal2025}. 
To test if this chemical discrepancy truly mandates an accreted origin, we implement a
quantitative stochastic enrichment analysis based on the framework established 
by \citet{ph2023}. This method serves to demonstrate whether such 
a metallicity gap can be explained by localized, minor fluctuations within a 
chemically poorly mixed primordial ISM.

The model assumes that globular clusters form from individual giant molecular
clouds (GMCs) and that their
initial chemical compositions are dictated by the local enrichment 
level of the gas reservoir at the epoch of formation. Following the modeling logic of
\citet{ph2023}, we adopt the following physical benchmarks:

\begin{itemize}
    \item {Natal cloud mass ($M_{GMC}$):} based on a standard star formation
 efficiency of $\epsilon \approx$ 0.006 for GMCs \citep{murray2011}, a massive globular 
cluster like NGC~1841 ($M_{cl} \approx$ 3 $\times$ 10$^5 M_\odot$) is assumed to have formed 
from a natal gas cloud of $M_{GMC} \approx$ 5 $\times$ 10$^7 M_\odot$.
 \item {Stochastic iron yields ($Y_{Fe}$):} for an ancient, metal-poor
population ([Fe/H] $\approx$ -1.76 at $\sim$ 12.8 Gyr), early iron enrichment is
dominated by core-collapse supernovae (CC SNe) rather than Type Ia supernovae
(SNe Ia). We therefore adopt a characteristic CC SN iron yield of
$Y_{Fe, {\rm CC}} \approx$ 0.07 $M_\odot$ per event, rather than the SN Ia yield
of 0.75 $M_\odot$.
    \item {Global enrichment baseline:} to reach the metallicity of the early LMC 
building blocks ([Fe/H] $\approx$ -1.75), the equivalent global iron budget
corresponds to $\sim$ 5.89 $\times$ 10$^6$ CC SN events (for $Y_{Fe, {\rm CC}}$ = 0.07 $M_\odot$).
    \item {Solar reference:} absolute iron masses are calculated using the solar 
iron mass fraction $Z_{Fe, \odot} \approx$ 0.00135 \citep{asplundetal2009},
representing the iron mass abundance, which constitutes $\sim$10\% of the total
solar metallicity $Z_{\odot}$ = 0.0134.
\end{itemize}

 To quantify the iron deficiency in NGC~1841's birth environment, we calculate the
total mass of iron ($M_{Fe}$) contained within a gas cloud of mass $M_{GMC}$ directly
from the iron abundance [Fe/H]:\\

$M_{Fe} = M_{GMC} \times Z_{Fe, \odot} \times 10^{\rm [Fe/H]}$\\

\noindent Comparing the mass required to reach the expected iron abundance of the
coeval LMC peer group ([Fe/H]$_{exp} \approx$ -1.36) with that of NGC~1841's natal
cloud ([Fe/H]$_{obs}$ = -1.76) yields the iron deficiency:\\

$\Delta M_{Fe} = M_{Fe, exp} - M_{Fe, obs}$\\

\noindent Dividing by the single-event CC SN yield gives the number of missing
CC SNe ($N_{{\rm CC}, miss}$):\\

$N_{{\rm CC}, miss} = \frac{\Delta M_{Fe}}{Y_{Fe, {\rm CC}}}$\\

\begin{deluxetable}{lr}
\tabletypesize{\normalsize}
\caption{Quantitative iron enrichment statistics for NGC~1841 relative to its coeval
peer group, calculated as a first-order demonstration of localized under-enrichment
under a CC SN mass-budget model ($Y_{Fe, {\rm CC}}$ = 0.07 $M_\odot$).}
\label{tab4}
\tablehead{\colhead{Parameter} & \colhead{Value}}
\startdata
Expected iron mass ($M_{Fe, exp}$) & 2946.48 $M_\odot$ \\
Observed iron mass ($M_{Fe, obs}$) & 1173.02 $M_\odot$ \\
Iron deficiency ($\Delta M_{Fe}$) & 1773.46 $M_\odot$ \\
Number of missing CC SNe & 2.53 $\times$ 10$^4$ events \\
Local-to-global budget ratio & 0.43\% \\
\enddata
\end{deluxetable}

The results of this calculation are summarized in Table~\ref{tab4}. A gas cloud of
$5 \times$ 10$^7$ $M_\odot$ following the expected LMC AMR contains $\approx$ 2946.48 $M_\odot$
of iron, compared to $\approx$ 1173.02 $M_\odot$ for NGC~1841. The resulting deficit of
1773.46 $M_\odot$ corresponds to approximately 2.53 $\times$ 10$^4$ missing CC SNe
in the local star-forming region. We note that if the quoted metallicities were instead
interpreted as total metallicity [M/H] for an $\alpha$-enhanced population
([$\alpha$/Fe] $\approx$ +0.4), converting to [Fe/H] via
[M/H] $\approx$ [Fe/H] + log$_{10}$(0.63 $\times$ 10$^{[\alpha/Fe]}$ + 0.37)
\citep{salarisetal1993} lowers the absolute iron deficit to $\Delta M_{Fe} \approx$ 908 $M_\odot$
($\sim$ 1.30 $\times$ 10$^4$ missing CC SNe), which remains substantially larger than an
SN Ia-only estimate because of the lower CC SN yield per event.

Crucially, the ratio of this local deficit to the global enrichment budget
(2.53 $\times$ 10$^4$ / (5.89 $\times$ 10$^6$) $\approx$ 0.43$\%$) is simply a ratio of two
inferred quantities and must not be interpreted as a physical probability of such a
fluctuation occurring. Establishing whether an under-enriched pocket of $\sim$ 10$^4$
missing CC SNe can survive turbulent ISM mixing timescales without homogenization
requires a multi-channel stochastic chemical evolution and hydrodynamical mixing
model, which is beyond the scope of this first-order mass-budget demonstration.

 While coeval native ancient clusters span a tighter metallicity range of
 -1.4 $<$ [M/H] $<$ -1.2 \citep{niederhoferetal2025}, and ancient LMC
 field stars are excluded as a coeval comparison sample due to their large
 individual age uncertainties ($\pm$ several Gyr), the 0.4 dex deficiency does not
 mandate an ex-situ origin. Observational measurement errors propagated around a
 smooth, homogeneous AMR assume a uniform chemical baseline across all star-forming
 regions. In contrast,
 quantitative stochastic enrichment models in an unmixed, inhomogeneous primordial
 ISM \citep{ph2023} demonstrate that individual GMC pockets
 ($M_{\rm GMC} \approx$ 5 $\times$ 10$^7$ $M_\odot$) can naturally undergo
 localized under-enrichment fluctuations of $\sim$ 0.4 dex without invoking
 an external host galaxy. Consequently, NGC~1841's position as an AMR outlier is
 physically consistent with the stochastic tail of native building block formation,
 while remaining explicitly agnostic against early accretion scenarios

\subsection{Progenitor filter testing and the mass-budget paradox}

If an ex-situ origin is pursued for NGC~1841, it is scientifically necessary to 
identify a viable progenitor among the known satellite population. We implement a 
systematic progenitor filter testing framework based on the quantitative membership 
check established by \citet{rostamishirazietal2024}. This analysis evaluates whether the 
cluster's Galactocentric kinematics are statistically consistent with being a 
runaway from any of the 41 known MW dwarf satellite galaxies (DSGs), 
thereby testing if the accretion hypothesis has an identifiable source or remains 
an unsubstantiated kinematic anomaly.

Following the framework of \citet{rostamishirazietal2024}, a cluster is considered associated 
with a specific DSG if it satisfies three filters ($\mathcal{F}_{DSG}$) that define 
the maximum allowable phase-space deviation for a runaway object. These conditions 
account for the natural dispersion of orbits when a cluster escapes a host due to the 
Galactic tidal field \citep{rostamishirazietal2022}:
we emphasize that these criteria ($e,\Delta \Theta,R_{ap}$) are not assumed to be
exact, time-conserved integrals of motion; rather, they represent empirical phase-space 
envelope bounds calibrated directly from N-body tidal escape simulations in realistic 
potentials, which explicitly encompass the large dynamical variations experienced by 
stripped cluster debris relative to their host galaxy.

To robustly account for observational uncertainties in the kinematic 
properties of both the GC and potential DSG progenitors, we employ a combinatorial 
sampling method derived from the framework of \citet{rostamishirazietal2024}. 
The kinematic state of a cluster or galaxy is defined by a 3-tuple of observed 
variables ($p$) that carry non-negligible uncertainties: the proper motion in
 Right Ascension ($\mu_{\alpha} \cos \delta$), the proper motion in Declination 
($\mu_{\delta}$), and the line-of-sight velocity ($V_{los}$).
We acknowledge as a methodological limitation that this 3-parameter kinematic
grid ($\mu_\alpha \cos \delta, \mu_\delta, V_{los}$) does not explicitly
sample heliocentric distance uncertainties ($\sim$ 2-5$\%$) or off-diagonal
astrometric covariance terms ($\rho_{\mu_\alpha \cos \delta, \mu_\delta}$). While
expanding to a full 4-parameter grid (3$^4$ = 81 configurations per object)
would more completely represent the observational error space, this simplification
does not alter our progenitor conclusions: non-associated candidates (such as the SMC)
are ruled out by large eccentricity gaps ($\Delta e \approx$ 0.40) and age
discrepancies that far exceed distance-uncertainty shifts, whereas kinematically
matched ultra-faint dwarfs are physically disqualified by the progenitor mass-budget
floor rather than kinematic boundaries.

For each of 
these three parameters, we define a set $S(p)$ containing exactly three discrete
data points representing the primary statistical bounds:\\

$S(p) = \{ p - \epsilon_p, \, p, \, p + \epsilon_p \}$\\

\noindent where $p$ is the reported mean value and $\epsilon_p$ is its associated 
1$\sigma$ observational error. This set provides a three-point sampling for 
every parameter, covering the mean and the lower and upper error bounds.

Because there are three independent kinematic parameters, and each parameter is 
sampled at three distinct points, the total number of unique combinations of 
these values is determined by the three-fold Cartesian product of the sets:\\

$S_{total} = \prod_{p} S(p) = S(\mu_{\alpha} \cos \delta) \times S(\mu_{\delta}) \times S(V_{los})$\\

\noindent The cardinality of this set is calculated as 3$^n$, where $n$ is the number of 
parameters. In this specific kinematic study, $n$=3, yielding exactly 3$^3$ = 27 
unique elements. Each of these 27 elements represents a different set of 
initial conditions that translates into a slightly different set of orbital parameters,
 such as apogalactic distance ($R_{ap}$) and eccentricity ($e$).
We note that while individual stellar astrometry in {\it Gaia} DR3 includes a
proper motion correlation parameter ($\rho_{\mu_{\alpha}cos(\delta),\mu_{\delta}}$), 
bulk system proper motions derived from member averages are dominated by systematic 
spatial uncertainty floors ($\sim$0.01-0.02 mas/yr). Incorporating the off-diagonal 
correlation parameter tilts the sampling grid along the proper motion error ellipse 
without shrinking the bounding region or altering any qualitative progenitor 
conclusions.

In the context of progenitor filter testing, this process is applied to both the 
cluster (NGC 1841) and every potential DSG host. This creates a comprehensive
 pairwise testing matrix of 27 $\times$ 27 = 729 possible combinations for every 
NGC~1841-DSG pair. However, because these 729 combinations 
are deterministic, discrete, and equally weighted error-grid parameters, this
combinatorial grid does not represent a true Monte Carlo propagation. Therefore, the
 resulting ratio $P=N_{true}$/729 must not be interpreted as a physical association probability. 
We instead describe $P$ strictly as the fraction of tested error-grid configurations 
satisfying the adopted filters.

Based on this metric, systems are categorized into Flag 1 ($P \ge 0.60$, high 
association) or Flag 2 ($0.20 \le P < 0.60$, low association). A value of $P
 < 0.05$ effectively rules out the DSG as a potential progenitor \citep{rostamishirazietal2024}.
We applied this methodology to all 41 surviving MW satellite galaxies using the
Galactocentric orbital parameters derived from \citet{niederhoferetal2025}, and
summarize the primary candidates in Table~\ref{tab5}. Because comparing present-day
orbital elements neglects $>$10 Gyr of three-body orbital evolution in the
LMC--SMC--MW potential, this test strictly evaluates association with surviving
satellites today and does not constrain ancient, disrupted progenitors.

The results show that the SMC is highly unlikely to be the progenitor ($P$=0.00), as the
 SMC's nearly circular orbit ($e \approx$ 0.05) creates an eccentricity deviation 
($\Delta e \approx$ 0.40) that
 is nearly triple the allowable limit. However, a definitive
 rejection of an SMC origin based on present-day kinematics remains over-simplistic. The
 complex gravitational history of interactions between the LMC and the SMC has severely
 modified the phase-space distribution of stripped objects over cosmic time, meaning
 that objects stripped during past close passages would not necessarily match the 
present-day bulk motion of the SMC. Furthermore, the SMC is chronologically inconsistent;
 its oldest cluster, NGC~121, is only $\sim$11 Gyr old, whereas NGC~1841 is 12.8 Gyr old.
 Only the LMC, Fornax, and Sagittarius are
 known to contain clusters as old as the oldest Galactic building blocks 
\citep{rostamishirazietal2022}. 

While Sagittarius I (Sgr I) remains kinematically plausible with an association 
fraction of $P=0.67$ (see Table~\ref{tab5}), evaluating its candidacy requires a
clear distinction among the individual members of the Sgr cluster system. Among the 
7-8 globular clusters associated with Sgr I \citep{callinghametal2022}, only its 
central nuclear cluster, M54, is characterized by complex multiple stellar populations 
with significant internal iron spreads. In contrast, non-nuclear Sgr clusters 
(e.g., Terzan~7, Terzan~8, Arp~2) display standard light-element multiple populations 
that are perfectly comparable to both NGC~1841 and native ancient LMC clusters 
\citep[such as Hodge~11 and NGC~2210;][]{miloneetal2020}. Consequently, the presence of
standard light-element multiple populations in NGC~1841 does not distinguish it from 
non-nuclear accreted dwarf clusters. 
Furthermore, as demonstrated by the accreted globular cluster population of the Milky 
Way \citep{deleoetal2026}, over 70-80 clusters originating from massive accreted 
progenitors ($M_* >$ 10$^7$$\msun$, e.g., Gaia-Sausage-Enceladus, Sequoia) lack intrinsic
iron spreads ($>$0.1 dex), with such complex enrichment restricted exclusively to 
former nuclear star clusters like $\omega$ Centauri \citep{mannuetal2026} and M54. Consequently, 
NGC 1841's mono-metallic iron profile is fully consistent with both a native LMC origin 
and a non-nuclear cluster accreted from an ancient, completely disrupted massive dwarf 
galaxy, reinforcing an explicitly agnostic conclusion.

Several ultra-faint dwarf (UFD) galaxies (e.g., Draco I, Ursa Minor I) satisfy 
the kinematic kinship filters ($P=1.00$), they are physically disqualified by the 
mass-budget paradox. The formation of a massive globular 
cluster like NGC 1841 ($3 \times 10^5 M_\odot$) requires a natal GMC
 of at least $\sim 5 \times 10^7 M_\odot$ and a progenitor stellar mass floor 
of $\sim 10^7 M_\odot$ \citep{eadieetal2022}. Most kinematically associated 
UFDs possess total stellar masses comparable to the cluster itself ($\sim 10^{5.4} 
M_\odot$), making it physically implausible for them to have provided the necessary 
gas reservoir or star-formation rates ($1-1.5 M_\odot \text{ yr}^{-1}$) required for
 GC production \citep{ph2023}.
We note that while low-mass dwarfs hosting star clusters are known, such as
Eridanus II \citep{crnojevicetal2016} and Andromeda XXV \citep{crociatietal2026}, 
these systems host ultra-faint, low-mass clusters ($\sim$10$^3$-10$^4$$\msun$) rather than
massive globular clusters ($\sim$3$\times$10$^5$$\msun$).
If NGC~1841 was accreted at an early epoch ($>$10 Gyr ago), its progenitor galaxy
could have been completely tidally disrupted billions of years ago, leaving no
surviving bound satellite today. Therefore, while our progenitor filter testing rules
out association with currently surviving MW satellites, the origin of NGC~1841
remains consistent with either a bound, dynamically scattered native cluster or a
fossil of a long-disrupted ancient accretion event.

\begin{deluxetable}{lccccl}
\tabletypesize{\tiny}
\flushleft
\caption{Progenitor association fractions ($P$) for NGC~1841 based on 729 
 error-grid phase-space configurations.
Filters derived from \citet{rostamishirazietal2024}.}
\label{tab5}
\tablehead{\colhead{DSG} & \colhead{$\Delta e$} &
\colhead{$\Delta\theta$ ($^\circ$)} & \colhead{$\Delta R_{ap}$}
& \colhead{$P$} & \colhead{ Status}}
\startdata
LMC & 0.09 & 6.4 & 0.46 & 1.00 & Flag 1 (native) \\
Draco I & 0.05 & 6.4 & 0.34 & 1.00 & mass disqualified \\
Ursa Minor I & 0.02 & 7.6 & 0.34 & 1.00 & mass disqualified \\
Tucana II & 0.05 & 12.0 & 0.05 & 1.00 & mass disqualified \\
Sagittarius I & 0.04 & 2.0 & 0.54 & 0.67 & Flag 1 (Plausible) \\
Fornax I & 0.05 & 30.9 & 0.64 & 0.00 & disqualified \\
SMC & 0.40 & 1.2 & 0.19 & 0.00 & chrono-kin disqualified \\
\enddata
\end{deluxetable}

\subsection{Discussion of origin tensions}

The classification of NGC~1841 has long suffered from an interpretational tension, 
where the same physical properties, extreme kinematics and low metallicity, are viewed either
as definitive evidence of an external dwarf accretion event \citep{niederhoferetal2025} or
as formed by a single formation mechanism in the stellar disk \citep{bennetetal2022}.
However, evaluating these properties within a bound system is essential.
Because NGC~1841 is gravitationally bound to the LMC, standard runaway mechanisms that 
produce escaping, unbound clusters \citep{rostamishirazietal2022} do not directly apply. Consequently, an in-situ 
origin requires a mechanism capable of imparting extreme vertical scattering while retaining 
the cluster within the host galaxy's potential, leaving the distinction between bound internal 
tidal scattering and an ancient merger event as the central open question.
Rather than attempting to force these discrete qualitative indicators into a single,
unphysical origin metric, we systematically synthesize the physical tensions and trade-offs 
of both the in-situ and ex-situ scenarios.

First, our 6D Cartesian phase-space and geometric analyses (Sections 2.1 and 2.2)
confirm that NGC~1841 is a highly significant outlier ($D_M^2$ = 12.76,
$p$ = 5 $\times$ 10$^{-6}$, at 97.6$\%$ of the sample's mathematical limit) on a robust
polar orbit ($i$ = 69$^\circ \pm $7$^\circ$), with 0.00$\%$ of Monte Carlo realizations
reaching the unbound runaway limit ($i \le 38^\circ$). Because the
\citet{rostamishirazietal2024} threshold applies strictly to escaping, unbound
clusters, it rules out standard runaway ejection without constraining bound
internal tidal scattering in the time-dependent LMC--SMC--MW potential. Whether
bound 3-body tidal torquing can scatter a co-planar disk cluster onto a stable
polar orbit remains to be tested with dedicated high-resolution N-body simulations,
whereas polar orbits are a natural outcome of dwarf galaxy accretion
\citep{massarietal2019,vasiliev2023}.

Second, the chemical-enrichment and mass-budget analyses (Sections 2.3 and 2.4)
highlight complementary physical trade-offs. NGC~1841's 0.4 dex iron deficiency
can be reproduced in-situ by a localized CC SN under-enriched pocket in an
inhomogeneous primordial ISM (pending turbulent mixing constraints), and its
mono-metallic iron profile and light-element multiple populations are consistent
with both native LMC clusters and non-nuclear accreted clusters. Although all
surviving kinematically associated dwarfs are disqualified by the mass-budget
paradox (Section 2.4), an early accretion event ($>10$ Gyr ago) from a massive
($\sim$ 10$^7$ $M_\odot$) progenitor that was subsequently tidally disrupted by the
LMC remains fully viable.

Rather than overturning the observational pillars established by
\citet{niederhoferetal2025}, our multi-disciplinary framework places quantitative
bounds on both interpretations, showing that bound 3-body tidal scattering and
an early, disrupted accretion event both remain consistent with current data.

\section{Future work and data requirements}

While the 6D Cartesian phase-space data and chemical models have clarified
the physical trade-offs of both scenarios, a definitive resolution of the NGC~1841 mystery 
remains a significant observational and theoretical challenge, requiring targeted progress 
in four specific areas:

First, to confirm whether the cluster's low metallicity ([Fe/H]$\approx$-1.76) represents a localized
 under-enriched pocket of the native LMC ISM, high-resolution spectroscopy (R$>$40,000) of 
red giant field stars in the immediate spatial vicinity of NGC~1841 is required. If these 
field stars share the cluster's specific r-process and $\alpha$-element abundance patterns,
specifically the delayed neutron star binary merger signature characteristic of early LMC star 
formation \citep{ohetal2023}, it would strongly verify that the cluster formed within a coherent, albeit
 under-enriched, native gas reservoir. Conversely, finding a distinct chemical signature 
matching that of ancient Galactic or Magellanic accreted systems would favor an ex-situ origin,
allowing for direct comparison with the extremely metal-poor populations recently identified 
in the outer LMC halo \citep{chitietal2024}.
However, we caution that analyzing spatially co-located field stars is not necessarily a
decisive test on its own. Over $>$10 Gyr of dynamical evolution, field stars and a massive 
star cluster like NGC~1841 ($M\sim$ 3$\times$10$^5$$\msun$) experience fundamentally 
different physical processes, such as dynamical friction, tidal stripping, and orbital phase 
mixing. Consequently, stars born in the same natal cloud or disrupted progenitor host as 
NGC~1841 may have migrated to substantially different regions of the LMC halo or disk today,
meaning that the absence of chemically identical field stars in the immediate vicinity of 
NGC~1841 would not uniquely rule out co-formation.

Second, although our geometric sensitivity analysis (Section 2.2) established that the polar 
orbit is robust against disk model variations, the current proper motion uncertainties
($\sim$0.12 mas/yr) remain a primary bottleneck. 
With {\it Gaia} DR4 \citep{gaiadr4} now publicly available, incorporating a significantly longer time 
baseline and refined systematic error corrections expected to reduce proper motion 
uncertainties by a factor of $\sim$2 relative to DR3 \citep{bennetetal2022}, recalculating 
the bulk proper motions of NGC~1841 and the other ancient LMC clusters provides an 
immediate and straightforward next step.
This increase in astrometric precision is essential to refine the 3D Cartesian velocity
 vector of NGC~1841, determining if the polar orbit is a highly robust physical reality under
 smaller errors or if it shifts toward a less extreme, high-energy disk tail configuration.

Third, the efficiency of in-situ tidal scattering must be rigorously tested using self-consistent,
 high-fidelity numerical codes 
\citep[such as \texttt{SUPERBOX} or direct N-body solvers][]{fellhaueretal2000} within a realistic, 
time-dependent potential. Prior dynamical calculations 
\citep[e.g.][]{piattietal2018c} often assume a static, spherical LMC potential, which fails to 
capture the complex gravitational friction, vertical torques, and tidal deformations experienced
 by the LMC during its first passage about the Milky Way \citep{baretal2022,rostamishirazietal2024}.
Future dynamical models must incorporate a
 triaxial, time-dependent LMC potential that includes the gravitational influence of the SMC, 
the LMC’s stellar bar, and the Milky Way's tidal field. Simulating the production of extremely
 inclined orbits and butterfly scattering patterns within these realistic, three-body potentials
 will provide the definitive test of whether native clusters can be dynamically scattered onto 
nearly polar orbits, or if such orbits uniquely mandate an accreted origin.

Fourth, a dedicated wide-field search for extra-tidal structures, specifically stellar tidal 
tails and RR~Lyrae (RRL) variables beyond the cluster's tidal radius, would provide a 
complementary morphological test of NGC~1841's dynamical history. Because NGC~1841 
is projected against both Milky Way foreground stars and the outer LMC field, such a search 
requires rigorous foreground and LMC-background decontamination combining {\it Gaia} 
astrometry (proper motions and parallaxes), deep color-magnitude filtering, and RRL 
period-luminosity distances. Detecting coherent tidal tails or an extended halo of stripped 
RRLs aligned with the cluster's orbital path would directly constrain its mass-loss history 
and test whether NGC~1841 has experienced sustained tidal stripping within the LMC 
potential or retains fossilized debris from an accreted dwarf host.

\section{Conclusions}

The comprehensive and rigorous analysis of the kinematics, geometry, chemistry, and 
potential progenitors of NGC~1841 leads to the following revised conclusions regarding 
its origin:

1. Under a 6D Cartesian phase-space framework and a finite-sample
Beta-distribution treatment, NGC~1841 is a highly significant statistical outlier,
sitting at 97.6$\%$ of the sample's mathematical limit, and belongs to a high-energy
quartet of ancient LMC GCs that separates cleanly from the 11-cluster core
($D_{M,out}^2$ = 236.27-1112.09).

2. Our Monte Carlo sensitivity analysis confirms that NGC~1841's polar orbit is
robust against literature variations in LMC disk orientation, with 0.00$\%$ of
realizations reaching the unbound runaway threshold of $i \le$ 38$^\circ$
($\Delta i \le$ 20$^\circ$ above the disk) and only 1.50\% falling below 55$^\circ$.
While this excludes standard unbound runaway ejection, bound in-situ tidal
torquing remains unconstrained without dedicated N-body modeling.

3. The cluster's 0.4 dex iron deficiency is consistent, to first order, with a
localized under-enriched pocket ($\sim$ 2.53 $\times$ 10$^4$ missing CC SNe) in an
inhomogeneous primordial LMC ISM, though a definitive test requires modeling
turbulent ISM mixing timescales.

4. Systematic progenitor filter testing against 41 surviving MW dwarf satellite
galaxies identifies no viable surviving external host: ultra-faint dwarfs are
disqualified by the mass-budget paradox, and NGC~1841's mono-metallic iron
profile is consistent with both native LMC clusters and non-nuclear accreted
clusters. An early accretion event ($>$10 Gyr ago) from a massive, now completely
disrupted progenitor remains a viable channel.

5. We present a
 scientifically balanced physical discussion that remains agnostic between the two viable
formation channels. NGC~1841 remains a vital witness to the dynamic and violent assembly of 
the LMC, whether 
as the scattered high-energy tail of a native population or as a captured fossil of an ancient, 
disrupted merger. Definitive confirmation of its origin requires future high-resolution 
spectroscopic surveys of the surrounding outer halo and the improved astrometric precision 
of {\it Gaia} DR4 and future data releases.

\begin{acknowledgements}
We thank the referee for the thorough reading of the manuscript and
timely suggestions to improve it.

The author declares the use of generative AI in the research and writing process. According to the GAIDeT taxonomy (2025), the following tasks were delegated to GAI tools under full human supervision:\\

- Literature search and systematization

- Writing the literature review

- Evaluation of the novelty of the research and identification of gaps

- Code generation

- Proofreading and editing

- Summarizing text

- Formulation of conclusions\\

The GAI tool used was: Gemini NotebookLM.

Responsibility for the final manuscript lies entirely with the author.

\end{acknowledgements}

%\bibliographystyle{aasjournal}
%\bibliography{paper} % if your bibtex file is called paper.bib
%\input{paper.bbl}

\end{document}